\documentclass[runningheads]{llncs}

\usepackage{accv}

\usepackage{accvabbrv}
\usepackage{graphicx}
\usepackage{booktabs}

\definecolor{mygray}{gray}{.9}
\definecolor{ForestGreen}{RGB}{34,139,34}

\usepackage{multirow}
\usepackage{booktabs}
\usepackage[table]{xcolor}
\usepackage{pifont}
\usepackage{tcolorbox}
\newcommand{\cmark}{\ding{51}} 
\newcommand{\xmark}{\ding{55}} 

\usepackage[accsupp]{axessibility}  

\usepackage{hyperref}

\usepackage{orcidlink}

\begin{document}

\title{RECAL-Bench: A Unified Benchmark for REalistic, Context Aware Listener's Reaction Generation} 

\titlerunning{RECAL-Bench}

\author{Lownish Rai Sookha\inst{1}\orcidlink{0009-0008-1001-8884} \and
Shreya Ghosh\inst{2}\orcidlink{0000-0002-2639-8374} \and
Mudasir Ganaie\inst{1}\orcidlink{0000-0002-3986-4434} \and
Abhinav Dhall\inst{3}\orcidlink{0000-0002-2230-1440}}

\authorrunning{L.~Sookha et al.}

\institute{Indian Institute of Technology Ropar, Rupnagar, India 
\email{\{lownish.23csz0010,mudasir\}@iitrpr.ac.in} \and
Indian Institute of Technology Kharagpur, Kharagpur, India
\email{shreya.ghosh@ai.iitkgp.ac.in} \and
Monash University, Melbourne, Australia\\
\email{abhinav.dhall@monash.edu}}

\maketitle

\begin{abstract}
  Listener reaction generation aims to synthesize realistic facial behaviours of a listener conditioned on a speaker's audio‑visual cues and the surrounding communication context such as inter-participant relationship and personality traits. Recent benchmarking efforts have advanced this task by incorporating richer contextual signals and exploring diverse 3D facial representations and behaviour analysis pipelines. However, this heterogeneity spanning across diverse annotation schemes, reaction taxonomies, evaluation protocols, and rendering choices has significantly impedes fair comparison and reproducibility across datasets. As a result, it remains difficult to disentangle genuine methodological progress from dataset or protocol specific effects. A unified benchmark is therefore critically needed to enable systematic evaluation and accelerate progress in this domain. In this work, we introduce \textit{RECAL‑Bench}, a unified benchmarking framework for listener head generation and facial gesture modeling, constructed from multiple publicly available corpora using a consistent processing pipeline. RECAL‑Bench emphasizes clearly defined speaker-listener roles, high‑quality listener segments, and temporally aligned audio‑visual streams. We provide unified annotations and features, standardized splits, and comprehensive evaluation protocols that assess reaction appropriateness, realism, and response diversity. Furthermore, we benchmark representative state‑of‑the ‑art models to establish strong baselines and expose open challenges. We believe RECAL‑Bench will support the development of more natural, context‑aware listener reaction generation systems. The project page is available at \href{https://lownish23csz0010.github.io/recal-bench/}{https://lownish23csz0010.github.io/recal-bench/}.
  
\end{abstract}

\section{Introduction}

Imagine a natural conversation between two people. One speaks while the other listens, not silently, but expressively. Subtle nods, raised eyebrows, brief smiles, or concerned frowns convey understanding, empathy~\cite{proverbio2026empathy} and engagement~\cite{sanghvi2011automatic}. These micro-reactions are effortless for humans, yet crucial for perceiving rapport and social presence. As AI-driven agents~\cite{hu2021dual} become increasingly common in communication, education and virtual collaboration, enabling them to listen as naturally as they speak is essential. Recent advances in Generative AI and 3D face modeling have expanded this task, enabling temporally coherent listener behaviors from rich audio-visual inputs~\cite{sookha2025survey}. Due to the limited availability of conversational datasets with reliable speaker-listener annotations~\cite{luo2026omniresponse}, we focus on one-to-one listener facial expression generation, where a single listener's facial responses are conditioned on a single speaker's behavior. This setting is widely adopted by existing approaches and provides a controlled framework for benchmarking listener behavior generation. Recent methods further incorporate longer conversational context, multi-modal conditioning, and expressive 3D facial representations, ranging from blendshapes and 3D Morphable Models (3DMMs) to dense meshes and video, bringing listener reaction generation closer to realistic conversational applications.


Despite this progress, the field lacks a unified benchmarking foundation. Existing datasets~\cite{geng2023affective, song2024react, song2025react} and benchmarks~\cite{zhou2022responsive, song2023multiple} differ in how listener reactions are defined, represented, annotated and evaluated, employing heterogeneous reaction taxonomies, temporal granularities, rendering choices and evaluation metrics~\cite{zhou2022responsive, song2024react, ng2022learning}. Speaker-listener roles are not always explicit, listener segments vary in quality and duration, and audio-visual alignment can be inconsistent. This heterogeneity hinders fair cross-dataset comparison and obscures whether performance gains arise from improved modeling or dataset-specific biases and protocols. A unified benchmark is therefore needed for rigorous and reproducible evaluation.

Most existing datasets predominantly feature a limited set of languages~\cite{vicox}, primarily English, restricting linguistic and cultural diversity. Several are also collected under constrained conversational settings~\cite{deng2025ccdb+, VandeventerARM15, aubrey2013cardiff, song2025react, busso2008iemocap}, such as pre-defined topics or current-affairs discussions, limiting coverage of the emotional diversity observed in natural interactions. These biases constrain listener response diversity and hinder model generalization to real-world conversations, making cross-method comparisons less reliable. Evaluation protocols further complicate this issue. Existing studies~\cite{sookha2025survey} employ different objective metrics and subjective user studies targeting aspects such as motion realism, temporal synchronization, response appropriateness, and perceptual quality~\cite{song2023react2023}. Differences in data splits, pre-processing pipelines and metric definitions make consistent comparison difficult and obscure genuine methodological improvements. Another source of variation is the choice of modality-specific features. Prior methods use heterogeneous audio, visual, and multi-modal representations~\cite{sookha2025survey}, ranging from handcrafted descriptors to features from large pre-trained models. Consequently, performance gains may arise from stronger input representations rather than architectural improvements, making it difficult to isolate the contribution of model design.

Finally, listener motion is represented using diverse 3DMM frameworks, each with distinct coefficient spaces and statistical assumptions~\cite{DECA:Siggraph2021, EMOCA:CVPR:2021, liu2025TEASER, wang2022faceverse}. These representations are not directly compatible, making quantitative comparisons across methods challenging, as differences in parameterization can affect reconstruction fidelity, motion dynamics, and perceptual realism.

\textbf{The main challenges in Listener Facial Expression Generation is listed below:}
\begin{enumerate}

    \item There is a lack of cross-setting generalization, evaluating model robustness across diverse languages, interaction settings and recording conditions.

    \item Evaluation protocols vary significantly, hindering fair comparison.

    \item Methods rely on heterogeneous feature extraction pipelines and input configurations.

    \item Different 3DMM frameworks introduce inconsistent facial representations.

\end{enumerate}

To address these challenges, we introduce a unified benchmarking and evaluation framework specifically designed for one-to-one listener facial expression generation. Our benchmark curates and harmonizes samples from multiple publicly available conversational datasets, focusing on high-quality listener segments and clearly defined speaker-listener roles. We standardize pre-processing pipelines and facial motion using a consistent 3DMM representation, and provide a comprehensive evaluation protocol for fair comparison across methods and modality settings. We further establish strong baselines using representative SOTA models under identical training and evaluation conditions, and evaluate their generalization across datasets with diverse recording conditions, interaction settings, and language distributions. This enables, to the best of our knowledge, the first controlled assessment of the robustness and cross-setting generalizability of listener facial expression generation models.

\textbf{Our contributions are as follows:}
\begin{enumerate}
     \item We introduce a unified benchmark for listener's reaction generation with standardized pre-processing and consistent speaker listener annotations, and reveal major inconsistencies in existing datasets, modalities, metrics, and facial representations.
    
    \item We establish a unified evaluation protocol across multiple 3DMM frameworks, including recent methods, with strong baselines for fair and reproducible comparison.
    
    \item We conduct cross-setting evaluation to asses the generalizability of the approaches under distribution shifts in language, participant demographics and recording setups.
    
\end{enumerate}

We believe this benchmark will serve as a foundation for more rigorous and comparable research, ultimately advancing the development of natural, context-aware listener's reaction generation systems.

\section{Related Works}

\noindent \textbf{Dyadic Conversational Datasets.}
A number of conversational datasets have been introduced to support the study of multi-modal dyadic human interaction domain, many of which have been adopted in prior work on listener's reaction modeling~\cite{ringeval2013introducing,palmero2021context,funk2024multilingual,aubrey2013cardiff, VandeventerARM15, deng2025ccdb+}. These datasets typically consist of dyadic, face-to-face interactions in which audio and visual signals are recorded. However, they were collected with diverse objectives, recording setups, and conversational constraints, resulting in substantial variability in their suitability for listener's reaction modeling tasks.

Early datasets such as RECOLA~\cite{ringeval2013introducing} provide multi-modal recordings of dyadic interactions originally designed for affective computing and continuous emotion prediction. NoXi~\cite{cafaro17_icmi} and its multi-lingual extension, NoXi-J~\cite{funk2024multilingual} capture tutoring-style expert-novice interactions across multiple languages and have been widely used to study conversational behaviour and participant engagement. UDIVA~\cite{palmero2021context} extends this line of work by including both dyadic and group interactions in controlled environments, enabling the analysis of personality traits and social dynamics.


More recent efforts focus on listener behavior generation. The REACT Challenge series~\cite{song2023react2023, song2024react, song2023multiple} re-purposes RECOLA, NoXi and UDIVA for listener facial expression modeling, while REACT 2025 introduces MARS~\cite{song2025react}, featuring natural conversations with rich multi-modal signals. RealTalk~\cite{geng2023affective} provides high-quality face-to-face conversations with diverse demographics and emotional expressions, while CCDb+~\cite{aubrey2013cardiff, VandeventerARM15, deng2025ccdb+} emphasizes communicative cues and listener backchannels. L2L~\cite{ng2022learning} explicitly targets listener reaction generation but has limited listener diversity. Finally, ViCo~\cite{zhou2022responsive} and ViCo-X~\cite{vicox} target visual communication and listener responses, respectively, but remain relatively small, with ViCo-X limited to Chinese conversations.

Thus, existing approaches employ diverse reaction taxonomies, temporal granularities, rendering choices, and evaluation protocols, typically optimised for specific datasets or representations. Speaker listener roles are not consistently defined, listener segments are uneven in duration and quality, and audio visual alignment is often unreliable. Such variability complicates fair comparison across datasets and obscures whether performance gains reflect modeling advances or dataset-specific biases, highlighting the absence of a unified and reproducible benchmark.

\noindent \textbf{Listener Facial Expression Generation.}
Listener facial expression generation aims to synthesize realistic listener responses conditioned on a speaker's behavior. Unlike talking head generation, which models speech-driven facial motions of the active speaker, listener modeling focuses on appropriate reactions such as nods, smiles, and subtle expressions conveying engagement and understanding~\cite{jonell2020let}. The task is challenging due to the stochastic, subtle, and context-dependent nature of listener behavior~\cite{mehrabian1974approach}.

Research in this domain has focused on learning listener reactions from multimodal speaker cues. RLHG~\cite{zhou2022responsive} generates responsive listener head movements conditioned on speaker behavior, emphasizing natural motion and engagement signaling, while PCHG~\cite{huang2022perceptual} incorporates perceptual constraints to improve the realism and appropriateness of generated responses. L2L~\cite{ng2022learning} further models listener reactions using audio-visual speaker features and a motion tokenizer that represents listener facial behaviors in a discrete token space, demonstrating the importance of the speaker's multi-modal cues.

More recent approaches adopt transformer-based and latent generative architectures to capture long-range dependencies and behavioral uncertainty. ListenFormer~\cite{liu2024listenformer} employs transformers to generate temporally coherent listener reactions by modeling extended speaker–listener interactions, whereas TransVAE~\cite{song2023react2023} uses a variational transformer framework to capture the stochastic nature of listener behavior through a latent distribution over plausible responses.


Despite steady progress, existing methods remain difficult to compare due to differences in training data, input modalities, facial representations, and evaluation protocols. Some rely solely on audio, while others use audio-visual or additional contextual information such as EEG signals~\cite{song2025react}. Listener motion is similarly represented using 2D landmarks or diverse 3DMMs. This methodological fragmentation hinders fair comparison and obscures genuine progress, motivating a unified and standardized benchmark.

\section{RECAL-Bench}
\label{sec:benchmarking}
We introduce RECAL-Bench, a unified benchmark for listener facial expression generation. The benchmark is built upon multiple publicly available dyadic conversational datasets, including RealTalk~\cite{geng2023affective}, NoXi~\cite{cafaro17_icmi}, MARS~\cite{song2025react}, NoXi-J~\cite{funk2024multilingual}, UDIVA~\cite{palmero2021context}, CCDb+~\cite{deng2025ccdb+}, ViCo~\cite{zhou2022responsive}, and ViCo-X~\cite{vicox}. These datasets capture face-to-face conversational interactions across diverse recording conditions, conversational settings, and languages, providing a broad range of speaker–listener dynamics, as shown in Table~\ref{tab:dataset_comparison}. To ensure consistency and comparability across datasets, we apply a unified processing pipeline to all data. This pipeline systematically identifies speaker–listener roles, extracts standardized facial motion representations, and aligns multi-modal signals, resulting in a coherent benchmark tailored for listener modeling.

\subsection{Unified Benchmarking}

\begin{figure}[!ht]
    \centering
    \includegraphics[width=1\linewidth]{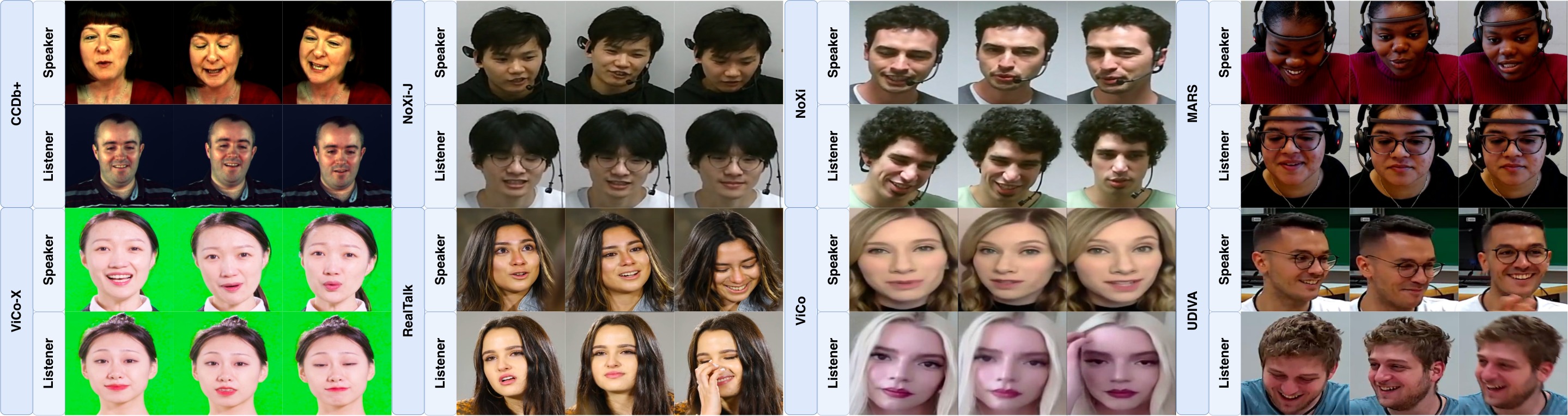}
    \caption{Sample Clips from RECAL-Bench}
    \label{fig:sample}
\end{figure}

From each dataset (RealTalk~\cite{geng2023affective}, NoXi~\cite{cafaro17_icmi}, MARS~\cite{song2025react}, NoXi-J~\cite{funk2024multilingual}, UDIVA~\cite{palmero2021context}, CCDb+~\cite{deng2025ccdb+}, ViCo~\cite{zhou2022responsive}, and ViCo-X~\cite{vicox}), we extract conversational segments in which both participants are visible and explicitly assigned speaker and listener roles. RECAL-Bench further incorporates NoXi-J, CCDb+, and ViCo-X, broadening the diversity of languages, demographics, conversational topics, and recording conditions. To facilitate fair comparison across methods, we standardize sequence duration, feature extraction, and 3D facial representations. Following L2L~\cite{ng2022learning}, only segments with a minimum of six seconds are retained to ensure sufficient conversational context and meaningful listener responses. Example speaker--listener pairs from RECAL-Bench are shown in Figure~\ref{fig:sample}.

\vspace{-1.9em}

\begin{figure}[!ht]
    \centering
    \includegraphics[width=1.0\linewidth]{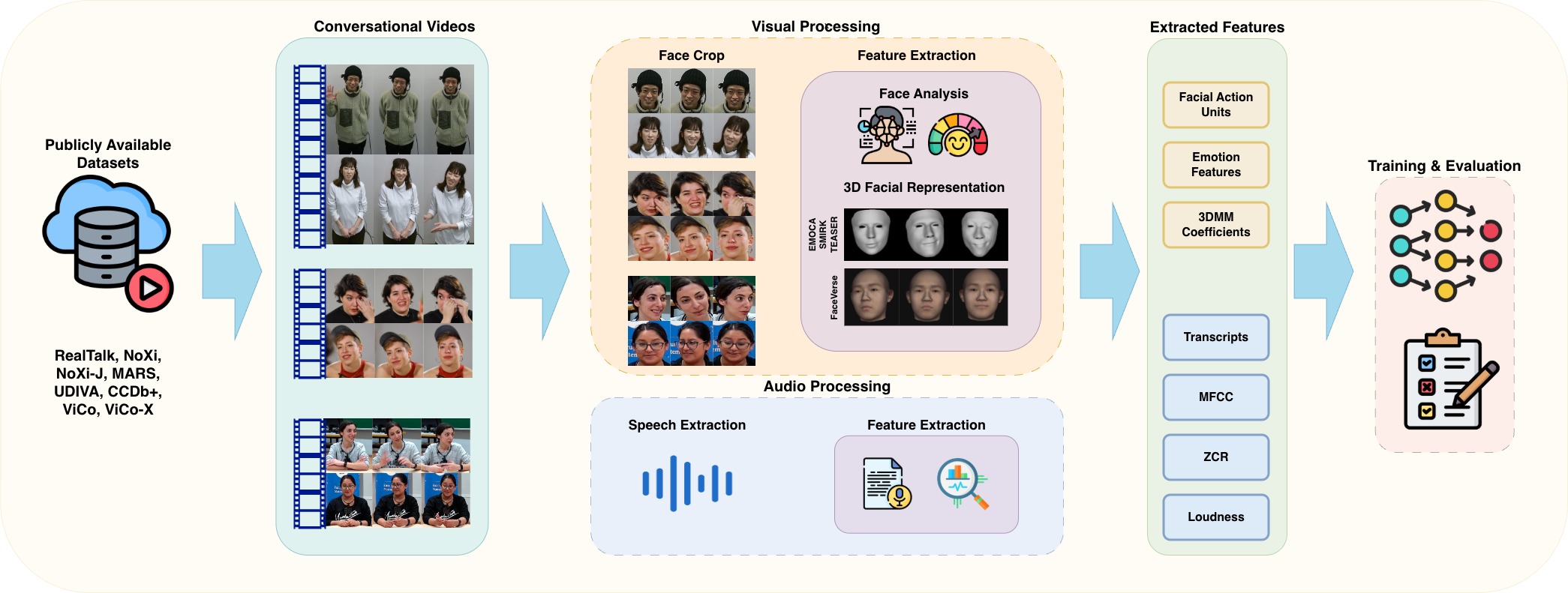}
    \caption{Overview of the RECAL-Bench pipeline. Conversational videos from multiple publicly available datasets are processed to extract speaker–listener segments. Visual features are obtained through face cropping, facial analysis, and multiple 3DMM representations, while audio features are extracted from speech signals. These multi-modal features, including facial action units, emotion features, 3DMM coefficients, transcripts, and acoustic descriptors, are used for training and evaluating listener facial expression generation models.}
    \label{fig:pipeline}
\end{figure}

\subsection{Unified Label and Feature space}
As shown in Figure~\ref{fig:pipeline}, after collecting conversational segments, we apply a unified preprocessing pipeline to extract facial, audio, and textual features required for listener facial expression modeling.

\textbf{Face Extraction:} For datasets that provide face crop annotations, we directly utilize the annotated face regions. For datasets without such annotations, faces are detected and cropped using InspireFace~\cite{inspirefaceHomeInspireFace}. This step ensures consistent face-centered inputs and standardized visual representations across all datasets.

\textbf{Facial Behavior Features:} From the cropped face videos, we extract several facial behavior features. Emotion categories and valence–arousal (VA) scores are obtained using EmoNet~\cite{toisoul2021estimation}, while facial Action Units (AUs) are extracted using LibreFace~\cite{chang2024libreface}. These features serve as additional annotations that describe the facial behavior of both the speaker and the listener.

\textbf{3D Facial Representation:} We extract 3DMM coefficients using TEASER~\cite{liu2025TEASER}, FaceVerseV4~\cite{wang2022faceverse}, EMOCA~\cite{EMOCA:CVPR:2021, DECA:Siggraph2021, filntisis2022visual}, and SMIRK~\cite{SMIRK:CVPR:2024}. As these frameworks employ different parameterizations and expression models, they capture facial motion at varying levels of detail. This enables benchmarking across diverse 3D facial representations.

\textbf{Speech and Text Features:} Speech transcripts are generated using Whisper-Large-v3~\cite{radford2022whisper}. Audio features are extracted following the protocol used in ViCo, enabling compatibility with existing listening head generation methods that rely on speaker audio cues.

This unified processing pipeline ensures consistent feature extraction across all source datasets, enabling fair training and evaluation within the proposed benchmark.

\vspace{-0.2cm}
\subsection{Dataset Statistics}
\vspace{-0.2cm}
Table~\ref{tab:dataset_comparison} summarizes the conversational segments obtained after pre-processing. While most datasets are primarily English, NoXi, NoXi-J, and ViCo-X provide multilingual coverage. NoXi includes approximately 5, 7, and 8 hours of German, French, and English conversations, respectively, plus 3 hours spanning Spanish, Indonesian, Italian, and Arabic, while NoXi-J contributes 11 hours of Japanese and 4 hours of Chinese. Despite the scale of datasets such as RealTalk (115 hours), only a subset meets our selection criteria (1,878 clips averaging 15.36 seconds), leaving in-the-wild data under-represented at just 18\% of RECAL-Bench.

\begin{table}[!ht]
\centering
\caption{Key characteristics of datasets used in RECAL-Bench.}
\label{tab:dataset_comparison}
\begin{tabular}{lccccccc}
\toprule
\rowcolor{gray!20}
\textbf{Dataset} & \textbf{Language} & \textbf{Setting} & \textbf{Type} & \textbf{Topic} & \textbf{LM} & \textbf{Tr/Val/Test} & \textbf{Total}\\
\midrule\midrule

RealTalk~\cite{geng2023affective} & English & ITW & D & F & \cmark & 1032/442/404 & 1878 \\

NoXi~\cite{cafaro17_icmi} & Multilingual & L & T–S & P & \cmark & 1491/406/726 & 2623 \\

NoXi-J~\cite{funk2024multilingual} & Japanese/Chinese & L & T–S & P & \xmark & 970/309/264 & 1543\\

MARS~\cite{song2025react} & English & L & D & P & \cmark & 2091/390/- & 2481 \\

UDIVA~\cite{palmero2021context} & English & L & D & F & \cmark & 1805/270/168 & 2243\\

CCDb+~\cite{deng2025ccdb+} & English & L & D & P & \xmark & 636/276/408 & 1320 \\

ViCo~\cite{zhou2022responsive} & English & ITW & D & F & \cmark & 398/43/42 & 483 \\

ViCo-X~\cite{vicox} & Chinese & L & D & P & \xmark & 43/11/4 & 58 \\ \hline

RECAL-Bench & Multilingual & L$+$ITW & D & P & \cmark & 8466/2147/2016 & 12629\\

\bottomrule
\end{tabular}
\footnotesize{\textbf{L}: Lab, \textbf{ITW}: In-The-Wild, \textbf{F}: Free conversation, \textbf{P}: Pre-defined, \textbf{T-S}: Teacher-Student, \textbf{D}: Dyadic}, \textbf{LM}: Listener Modeling
\end{table}

\section{Experiments}

\subsection{Baselines}

We evaluate the unified benchmark using four representative baseline methods, chosen based on their relevance to existing listener facial expression generation benchmarks, state-of-the-art performance and the availability of public source code to ensure reproducibility.

\noindent \textbf{Responsive Listening Head Generation (RLHG)}~\cite{zhou2022responsive}: RLHG utilizes speaker audio features and identity-free 3DMM coefficients as input, along with a reference frame of the listener. The listener facial motion is generated sequentially using an LSTM-based architecture.

\noindent  \textbf{Perceptual Conversation Head Generation (PCHG)}~\cite{huang2022perceptual}: PCHG primarily relies on speaker audio features, combined with initial frame parameters, to generate listener motion using an LSTM-based framework.

\noindent  \textbf{Learning to Listen (L2L)}~\cite{ng2022learning}: L2L adopts a two-stage architecture consisting of a VQ-VAE-based motion tokenizer and a transformer-based predictor. The model takes speaker audio features and motion coefficients, along with past listener motion tokens, to auto-regressively generate future motion tokens.

\noindent  \textbf{ListenFormer}~\cite{liu2024listenformer}: ListenFormer is a transformer-based model that employs an audio-motion attention fusion mechanism to learn robust cross-modal representations. The listener motion is decoded using a transformer decoder conditioned on the listener reference frame.

\noindent \textbf{DiffListener}~\cite{jung2025difflistener}: DiffListener is a non-autoregressive discrete diffusion framework that generates listener reactions from speaker audio, facial, and textual cues. By explicitly modeling facial dynamics through differential facial features, it produces coherent and context-aware listener behaviors.

\subsection{Evaluation Metrics}

Following standard evaluation protocols~\cite{ng2022learning, ng2023can, song2023multiple}, we evaluate listener facial expression generation using objective metrics that measure appropriateness, speaker synchrony and motion diversity.

\textbf{Appropriateness:} We assess the fidelity of generated listener motions using the \textbf{L2 Error}, which measures the discrepancy between the predicted motion $\hat{\mathbf{y}}$ and the ground-truth motion $\mathbf{y}$, and the \textbf{Fr\'echet Distance (FD)}, which evaluates the similarity between the distributions of generated and ground-truth listener behaviours.

\textbf{Speaker Synchrony:} We evaluate speaker--listener alignment using the \textbf{Paired Fr\'echet Distance (P-FD)}, which quantifies the distributional similarity between speaker 3DMM features $\mathbf{x}$ and generated listener features $\hat{\mathbf{y}}$.

\textbf{Motion Diversity:} We evaluate the expressiveness and variability of generated listener behaviors using \textbf{Variation}, which captures temporal dynamics within a sequence, and \textbf{Diversity}, which measures the variability across different generated responses in the dataset.

\subsection{Implementation Details}

The data processing and experiments are conducted on an NVIDIA RTX 4000 GPU with 20 GB of memory and 128 GB of RAM. To ensure consistency across all experiments, we adopt the hyperparameter settings of each baseline as reported in their respective papers. 

For each dataset, we compute the mean and standard deviation over the training set across all 3DMM representations, and use these statistics for normalization. In the generalization across settings (Section~\ref{sec:da}), normalization is performed using the mean and standard deviation of the source dataset.

\section{Results}
\subsection{In-Dataset Evaluation}
\setlength{\tabcolsep}{0.7pt}
\renewcommand{\arraystretch}{0.82}

\begin{table}[!ht]
\centering
\footnotesize
\caption{Benchmark results on RECAL-Bench using the TEASER representation.}
\label{tab:teaser_results}

\begin{tabular}{lcccccccccc}
\toprule

\multirow{2}{*}{\textbf{Model}} &
\multicolumn{2}{c}{\textbf{L2}~$\downarrow$} &
\multicolumn{2}{c}{\textbf{FD}~$\downarrow$} &
\multicolumn{2}{c}{\textbf{P-FD}~$\downarrow$} &
\multicolumn{2}{c}{\textbf{Variation}~$\uparrow$} &
\multicolumn{2}{c}{\textbf{Diversity}~$\uparrow$} \\

\cmidrule(lr){2-3}
\cmidrule(lr){4-5}
\cmidrule(lr){6-7}
\cmidrule(lr){8-9}
\cmidrule(lr){10-11}

& Val & Test & Val & Test & Val & Test & Val & Test & Val & Test \\
\midrule
\rowcolor{gray!20}
\multicolumn{11}{c}{\textit{RealTalk}} \\

RLHG & 1.607 & 1.886 & 14.754 & 23.522 & 22.527 & \textbf{24.473} & 1.414 & 1.307 & 239.680 & 231.397 \\
PCHG & 2.105 & 2.470 & 16.357 & 22.740 & \textbf{17.396} & 26.711 & 1.703 & 1.834 & 267.326 & 265.353 \\
L2L & 2.989 & 3.266 & 93.060 & 107.647 & 66.153 & 66.492 & 0.462 & 0.463 & 55.707 & 56.014 \\
ListenFormer & \textbf{0.281} & \textbf{0.332} & \textbf{0.080} & \textbf{1.035} & 27.373 & 33.573 & \textbf{2.558} & \textbf{2.628} & \textbf{322.538} & \textbf{318.263} \\

DiffListener & 3.712 & 3.719 & 26.849 & 301.812 & 29.531 & 27.980 & 1.348 & 1.234 & 141.145 & 137.729 \\

\midrule
\rowcolor{gray!20}
\multicolumn{11}{c}{\textit{NoXi}} \\

RLHG & 1.170 & 1.092 & 33.497 & 26.848 & \textbf{0.512} & \textbf{33.750} & 0.491 & 0.500 & 89.22 & 89.676 \\
PCHG & 0.608 & 0.860 & 4.320 & 3.830 & 48.006 & 36.544 & 0.983 & 1.213 & 126.889 & 138.870 \\
L2L & 1.571 & 1.996 & 52.368 & 71.528 & 58.060 & 71.195 & 0.250 & 0.249 & 42.007 & 41.916 \\
ListenFormer & \textbf{0.166} & \textbf{0.188} & \textbf{0.962} & \textbf{0.775} & 42.827 & 34.032 & \textbf{1.202} & \textbf{1.519} & \textbf{140.24} & \textbf{156.463} \\

DiffListener & 1.766 & 2.132 & 46.152 & 66.675 & 48.112 & 63.911 & 0.323 & 0.327 & 69.047 & 68.768 \\

\midrule
\rowcolor{gray!20}
\multicolumn{11}{c}{\textit{NoXi-J}} \\

RLHG & 1.094 & 1.091 & 22.180 & 26.824 & 34.589 & 33.714 & 0.582 & 0.499 & 97.830 & 89.603 \\
PCHG & 0.730 & 0.606 & 4.487 & 5.423 & 17.328 & 18.827 & 0.828 & 0.773 & 117.259 & 113.064 \\
L2L & 1.408 & 1.369 & 44.894 & 45.033 & 53.004 & 54.314 & 0.226 & 0.226 & 39.247 & 39.230 \\
ListenFormer & \textbf{0.203} & \textbf{0.211} & \textbf{1.577} & \textbf{2.392} & 11.277 & \textbf{13.947} & \textbf{1.031} & \textbf{0.966} & \textbf{130.777} & \textbf{124.693} \\

DiffListener & 1.418 & 1.397 & 32.649 & 34.923 & 41.166 & 41.612 & 0.289 & 0.313 & 67.763 & 70.686 \\

\midrule
\rowcolor{gray!20}
\multicolumn{11}{c}{\textit{MARS}} \\

RLHG & 0.614 & - & 3.904 & - & 31.630 & - & 1.190 & - & 139.974 & - \\
PCHG & 0.633 & - & 2.479 & - & 30.348 & - & 1.329 & - & 148.538 & - \\
L2L & 1.884 & - & 54.892 & - & \textbf{69.498}& - & 0.309 & - & 0.309 & - \\
ListenFormer & \textbf{0.137} & - & \textbf{0.392} & - & \textbf{26.008} & - & \textbf{1.544} & - & \textbf{160.301} & - \\

DiffListener & 2.180 & - & 30.473 & - & 49.840 & - & 0.612 & - & 97.991 & - \\

\midrule
\rowcolor{gray!20}
\multicolumn{11}{c}{\textit{UDIVA}} \\

RLHG & 1.998 & 1.867 & 47.754 & 47.063 & 53.183 & 68.483 & 1.662 & 1.735 & 158.858 & 163.909 \\
PCHG & 1.746 & 1.411 & 7.225 & 18.959 & 24.793 & 37.035 & 2.825 & 2.596 & 213.532 & 206.529 \\
L2L & 4.090 & 3.546 & 152.442 & 135.239 & 144.981 & 147.624 & 0.579 & 0.578 & 59.151 & 59.839 \\
ListenFormer & \textbf{0.428} & \textbf{0.389} & \textbf{3.984} & \textbf{4.813} & \textbf{18.968} & \textbf{29.665} & \textbf{3.051} & \textbf{2.809} & \textbf{223.719} & \textbf{215.971} \\

DiffListener & 3.265 & 3.084 & 86.693 & 84.814 & 79.613 & 93.301 & 0.971 & 0.890 & 123.130 & 118.331 \\

\midrule
\rowcolor{gray!20}
\multicolumn{11}{c}{\textit{CCDb+}} \\

RLHG & 0.818 & 0.895 & 13.527 & 26.565 & 21.857 & 26.540 & 0.744 & 0.618 & 104.446 & 79.787 \\
PCHG & 0.692 & 0.482 & 4.513 & \textbf{1.785} & 25.429 & 1.798 & 1.087 & 0.902 & 129.172 & 104.604 \\
L2L & 1.660 & 1.361 & 49.760 & 49.326 & 59.751 & 49.326 & 0.339 & 0.314 & 47.846 & 39.053 \\
ListenFormer & \textbf{0.205} & \textbf{0.177} & \textbf{1.144} & 2.289 & \textbf{15.805} & \textbf{0.232} & \textbf{1.264} & \textbf{0.963} & \textbf{139.285} & \textbf{109.217} \\

DiffListener & 2.750 & 3.418 & 62.201 & 96.376 & 47.831 & 96.354 & 1.439 & 2.247 & 126.850 & 152.931 \\

\midrule
\rowcolor{gray!20}
\multicolumn{11}{c}{\textit{ViCo}} \\

RLHG & 0.950 & 0.952 & 25.656 & 35.830 & 47.514 & 53.337 & 1.171 & 0.684 & 139.08 & 106.665 \\
PCHG & 1.009 & 0.467 & 15.618 & \textbf{6.597} & 50.976 & 55.198 & 1.737 & 1.098 & 171.789 & \textbf{135.879} \\
L2L & 3.679 & 2.978 & 160.436 & 133.844 & 118.318 & 116.413 & 0.371 & 0.372 & 48.865 & 48.182\\
ListenFormer & \textbf{0.313} & \textbf{0.408} & \textbf{3.040} & 9.606 & \textbf{47.025} & \textbf{45.907} & \textbf{1.992} & \textbf{1.105} & \textbf{182.947} & 15.233 \\

DiffListener & 3.641 & 3.129 & 128.698 & 133.281 & 102.163 & 104.047 & 0.834 & 0.416 & 114.200 & 81.280 \\

\midrule
\rowcolor{gray!20}
\multicolumn{11}{c}{\textit{ViCo-X}} \\

RLHG & 0.660 & 0.854 & 37.592 & 49.386 & \textbf{65.683} & \textbf{82.712} & 0.012 & 0.009 & 9.244 & 0.000 \\
PCHG & \textbf{0.501} & \textbf{0.578} & \textbf{22.420} & \textbf{31.492} & 85.590 & 179.444 & \textbf{0.406} & 0.050 & \textbf{71.023} & 0.000 \\
L2L & 1.392 & 0.901 & 77.330 & 52.432 & 117.031 & 147.205 & 0.172 & \textbf{0.174} & 0.036 & 0.000 \\
ListenFormer & 1.234 & 2.222 & 74.651 & 127.443 & 71.355 & 199.760 & 0.179 & 0.062 & 45.751 & 0.000 \\

DiffListener & 1.059 & 1.022 & 50.348 & 53.242 & 78.571 & 119.098 & 0.243 & 0.188 & 63.664 & 0.000 \\

\bottomrule

\end{tabular}
\end{table}

\setlength{\tabcolsep}{0.7pt}
\renewcommand{\arraystretch}{0.82}

\begin{table}[!ht]
\centering
\footnotesize
\caption{Benchmark results on RECAL-Bench using the SMIRK representation.}
\label{tab:smirk_results}

\begin{tabular}{lcccccccccc}
\toprule

\multirow{2}{*}{\textbf{Model}} &
\multicolumn{2}{c}{\textbf{L2}~$\downarrow$} &
\multicolumn{2}{c}{\textbf{FD}~$\downarrow$} &
\multicolumn{2}{c}{\textbf{P-FD}~$\downarrow$} &
\multicolumn{2}{c}{\textbf{Variation}~$\uparrow$} &
\multicolumn{2}{c}{\textbf{Diversity}~$\uparrow$} \\

\cmidrule(lr){2-3}
\cmidrule(lr){4-5}
\cmidrule(lr){6-7}
\cmidrule(lr){8-9}
\cmidrule(lr){10-11}

& Val & Test & Val & Test & Val & Test & Val & Test & Val & Test \\

\midrule
\rowcolor{gray!20}
\multicolumn{11}{c}{\textit{RealTalk}} \\

RLHG & 0.471 & 0.531 & 4.860 & 4.979 & 6.988 & 8.086 & 0.383 & 0.389 & 126.258 & 126.526 \\
PCHG & 0.578 & 0.567 & 2.286 & 2.156 & \textbf{4.547} & \textbf{5.481} & 0.562 & 0.571 & 152.944 & 151.946 \\
L2L & 0.836 & 0.871 & 26.031 & 27.984 & 24.289 & 23.309 & 0.140 & 0.140 & 31.302 & 31.218 \\
ListenFormer & \textbf{0.077} & \textbf{0.077} & \textbf{0.249} & \textbf{0.222} & 5.413 & 6.320 & \textbf{0.713} & \textbf{0.731} & \textbf{173.458} & \textbf{174.806} \\

DiffListener & 1.794 & 1.095 & 8.477 & 8.370 & 9.141 & 10.550 & 0.415 & 0.440 & 79.025 & 80.592 \\

\midrule
\rowcolor{gray!20}
\multicolumn{11}{c}{\textit{NoXi}} \\

RLHG & 0.432 & 0.472 & 11.345 & 10.529 & 14.114 & 15.069 & 0.200 & 0.218 & 57.09 & 59.378 \\
PCHG & 0.217 & 0.265 & 1.042 & 0.957 & 16.459 & 11.369 & 0.349 & 0.415 & 74.800 & 81.866 \\
L2L & 0.552 & 0.695 & 19.802 & 26.892 & 22.983 & 26.700 & 0.085 & 0.086 & 23.776 & 22.787 \\
ListenFormer & \textbf{0.044} & \textbf{0.050} & \textbf{0.463} & \textbf{0.509} & \textbf{16.068} & \textbf{10.299} & \textbf{0.421} & \textbf{0.494} & \textbf{82.666} & \textbf{90.174} \\

DiffListener & 0.611 & 0.777 & 18.438 & 24.657 & 22.100 & 26.695 & 0.117 & 0.124 & 42.535 & 43.740 \\

\midrule
\rowcolor{gray!20}
\multicolumn{11}{c}{\textit{NoXi-J}} \\

RLHG & 0.326 & 0.317 & 4.519 & 5.088 & 6.531 & 6.912 & 0.230 & 0.232 & 60.858 & 61.394 \\
PCHG & 0.214 & 0.192 & 1.063 & 1.007 & 3.765 & 4.220 & 0.241 & 0.297 & 63.071 & 68.615 \\
L2L & 0.413 & 0.495 & 13.459 & 17.939 & 14.751 & 18.013 & 0.074 & 0.073 & 22.637 & 22.408 \\
ListenFormer & \textbf{0.049} & \textbf{0.056} & \textbf{0.341} & \textbf{0.671} & \textbf{2.788} & \textbf{3.121} & \textbf{0.316} & \textbf{0.349} & \textbf{72.598} & \textbf{76.105} \\

DiffListener & 0.431 & 0.477 & 8.954 & 11.243 & 9.838 & 11.443 & 0.112 & 0.114 & 42.520 & 42.750 \\

\midrule
\rowcolor{gray!20}
\multicolumn{11}{c}{\textit{MARS}} \\

RLHG & 0.225 & - & 2.193 & - & 7.157 & - & 0.457 & - & 84.980 & - \\
PCHG & 0.219 & - & 10.062 & - & 6.567 & - & 0.521 & - & 90.219 & - \\
L2L & 0.758 & - & 25.333 & - & 22.254 & - & 0.118 & - & 28.107 & - \\
ListenFormer & \textbf{0.045} & - & \textbf{0.340} & - & \textbf{6.451} & - & \textbf{0.630} & - & \textbf{99.045} & - \\

DiffListener & 0.815 & - & 12.309 & - & 14.058 & - & 0.207 & - & 56.973 & - \\

\midrule
\rowcolor{gray!20}
\multicolumn{11}{c}{\textit{UDIVA}} \\

RLHG & 0.642 & 0.676 & 20.591 & 25.610 & 20.540 & 24.391 & 0.202 & 0.199 & 57.024 & 56.375 \\
PCHG & 0.551 & 0.478 & 3.462 & 4.988 & 7.759 & 11.377 & 0.573 & 0.685 & 96.679 & 106.561 \\
L2L & 0.916 & 0.981 & 32.034 & 38.992 & 31.359 & 34.461 & 0.135 & 0.127 & 29.760 & 29.167 \\
ListenFormer & \textbf{0.103} & \textbf{0.106} & \textbf{0.810} & \textbf{1.090} & \textbf{6.154} & \textbf{8.224} & \textbf{0.694} & \textbf{0.780} & \textbf{107.576} & \textbf{114.320} \\

DiffListener & 0.981 & 1.044 & 20.177 & 28.025 & 17.873 & 22.318 & 0.228 & 0.204 & 60.258 & 57.351 \\

\midrule
\rowcolor{gray!20}
\multicolumn{11}{c}{\textit{CCDb+}} \\

RLHG & 0.314 & 0.331 & 4.190 & 10.111 & 6.089 & 10.111 & 0.221 & 0.146 & 58.868 & 43.514 \\
PCHG & 0.227 & 0.146 & 1.359 & 1.046 & 5.612 & 1.043 & 0.352 & 0.268 & 73.534 & 60.629 \\
L2L & 0.608 & 0.579 & 31.865 & 31.579 & 31.987 & 31.578 & 0.107 & 0.107 & 0.072 & 0.068 \\
ListenFormer & \textbf{0.066} & \textbf{0.056} & \textbf{0.711} & \textbf{0.964} & \textbf{4.647} & \textbf{0.093} & \textbf{0.400} & \textbf{0.319} & \textbf{79.386} & \textbf{65.568} \\

DiffListener & 0.595 & 0.520 & 11.407 & 12.856 & 9.182 & 12.856 & 0.146 & 0.106 & 47.816 & 37.578 \\

\midrule
\rowcolor{gray!20}
\multicolumn{11}{c}{\textit{ViCo}} \\

RLHG & 0.270 & 0.298 & 6.190 & 9.058 & 14.762 & 14.780 & 0.513 & 0.336 & 89.428 & 73.959 \\
PCHG & 0.278 & 0.173 & 2.974 & 2.012 & 15.793 & 14.276 & 0.601 & \textbf{0.489} & 99.110 & \textbf{89.292} \\
\textbf{}L2L & 1.342 & 1.419 & 61.511 & 68.549 & 50.982 & 63.609 & 0.108 & 0.111 &25.128 & 25.950\\
ListenFormer & \textbf{0.100} & \textbf{0.102} & \textbf{1.320} & 1.792 & \textbf{13.370} & \textbf{12.053} & \textbf{0.646} & 0.461 & \textbf{103.390} & 87.416 \\

DiffListener & 1.102 & 1.149 & 38.837 & 45.211 & 31.268 & 36.827 & 0.161 & 0.112 & 50.813 & 42.579 \\

\midrule
\rowcolor{gray!20}
\multicolumn{11}{c}{\textit{ViCo-X}} \\

RLHG & \textbf{0.215} & 0.282 & 11.968 & 16.101 & \textbf{26.153} & \textbf{43.338} & 0.008 & 0.006 & 8.623 & 0.000 \\
PCHG & 0.225 & \textbf{0.143} & \textbf{9.914} & \textbf{7.213} & 39.057 & 81.341 & \textbf{0.168} & 0.018 & \textbf{44.976} & 0.000 \\
L2L & 0.384 & 0.379 & 21.414 & 22.026 & 43.028 & 60.686 & 0.046 & 0.047 & 0.059 & 0.000 \\
ListenFormer & 0.373 & 1.080 & 21.952 & 62.113 & 27.927 & 78.780 & 0.074 & \textbf{0.022} & 29.971 & 0.000 \\

DiffListener & 0.299 & 0.198 & 14.745 & 10.717 & 35.332 & 68.027 & 0.042 & 0.017 & 26.361 & 0.000 \\

\bottomrule

\end{tabular}
\end{table}

\setlength{\tabcolsep}{0.7pt}
\renewcommand{\arraystretch}{0.82}

\begin{table}[!ht]
\centering
\footnotesize
\caption{Benchmark results on RECAL-Bench using the EMOCA representation.}
\label{tab:emoca_results}

\begin{tabular}{lcccccccccc}
\toprule

\multirow{2}{*}{\textbf{Model}} &
\multicolumn{2}{c}{\textbf{L2}~$\downarrow$} &
\multicolumn{2}{c}{\textbf{FD}~$\downarrow$} &
\multicolumn{2}{c}{\textbf{P-FD}~$\downarrow$} &
\multicolumn{2}{c}{\textbf{Variation}~$\uparrow$} &
\multicolumn{2}{c}{\textbf{Diversity}~$\uparrow$} \\

\cmidrule(lr){2-3}
\cmidrule(lr){4-5}
\cmidrule(lr){6-7}
\cmidrule(lr){8-9}
\cmidrule(lr){10-11}

& Val & Test & Val & Test & Val & Test & Val & Test & Val & Test \\
\midrule
\rowcolor{gray!20}
\multicolumn{11}{c}{\textit{RealTalk}} \\

RLHG & 0.609 & 0.613 & 6.449 & 6.413 & 18.149 & 18.375 & 0.489 & 0.485 & 138.073 & 137.085 \\
PCHG & 0.705 & 0.680 & 4.165 & 4.464 & \textbf{13.327} & 14.490 & 0.599 & 0.574 & 155.331 & 152.086 \\
L2L & 1.133 & 1.139 & 56.786 & 57.762 & 60.862 & 62.143 & 0.145 & 0.145 & 0.526 & 0.518 \\
ListenFormer & \textbf{0.074} & \textbf{0.070} & \textbf{0.383} & \textbf{0.196} & 13.488 & \textbf{13.729} & \textbf{0.900} & \textbf{0.886} & \textbf{191.592} & \textbf{190.099} \\

DiffListener & 1.364 & 1.359 & 122.501 & 113.137 & 20.584 & 20.335 & 0.430 & 0.453 & 80.880 & 82.952 \\

\midrule
\rowcolor{gray!20}
\multicolumn{11}{c}{\textit{NoXi}} \\

RLHG & 0.541 & 0.592 & 14.449 & 15.153 & 35.122 & 22.356 & 0.188 & 0.205 & 53.763 & 56.388 \\
PCHG & 0.309 & 0.344 & 2.267 & 1.605 & 31.464 & 12.934 & 0.390 & 0.415 & 78.284 & 82.669 \\
L2L & 0.708 & 0.733 & 23.513 & 24.481 & 45.196 & 30.251 & 0.114 & 0.112 & 27.710 & 27.507 \\
ListenFormer & \textbf{0.056} & \textbf{0.055} & \textbf{0.575} & \textbf{0.591} & \textbf{26.486} & \textbf{11.264} & \textbf{0.537} & \textbf{0.573} & \textbf{92.614} & \textbf{95.322} \\

DiffListener & 0.895 & 0.967 & 20.470 & 20.767 & 41.934 & 24.850 & 0.256 & 0.268 & 62.277 & 63.823 \\

\midrule
\rowcolor{gray!20}
\multicolumn{11}{c}{\textit{NoXi-J}} \\

RLHG & 0.484 & 0.472 & 9.192 & 10.248 & 11.834 & 10.541 & 0.263 & 0.243 & 63.404 & 61.093 \\
PCHG & 0.407 & 0.300 & 2.300 & 2.497 & 8.366 & 8.217 & 0.460 & 0.444 & 84.411 & 83.324 \\
L2L & 0.796 & 0.855 & 38.831 & 41.415 & 40.242 & 39.760 & 0.093 & 0.093 & 0.301 & 0.292 \\
ListenFormer & \textbf{0.061} & \textbf{0.060} & \textbf{0.611} & \textbf{0.786} & \textbf{6.822} & \textbf{7.584} & \textbf{0.609} & \textbf{0.613} & \textbf{99.026} & \textbf{98.249} \\

DiffListener & 0.888 & 0.896 & 12.385 & 12.454 & 14.108 & 13.891 & 0.311 & 0.279 & 68.178 & 65.250 \\

\midrule
\rowcolor{gray!20}
\multicolumn{11}{c}{\textit{MARS}} \\

RLHG & 0.307 & - & 3.015 & - & 12.660 & - & 0.454 & - & 82.736 & - \\
PCHG & 0.317 & - & 1.434 & - & \textbf{10.559} & - & 0.543 & - & 91.539 & - \\
L2L & 0.891 & - & 29.976 & - & 34.445 & - & 0.148 & - & 30.182 & - \\
ListenFormer & \textbf{0.037} & - & \textbf{0.133} & - & 10.778 & - & \textbf{0.712} & - & \textbf{106.026} & - \\

DiffListener & 1.038 & - & 11.598 & - & 18.731 & - & 0.322 & - & 70.028 & - \\

\midrule
\rowcolor{gray!20}
\multicolumn{11}{c}{\textit{UDIVA}} \\

RLHG & 0.637 & 0.617 & 11.525 & 14.556 & 12.473 & 14.801 & 0.335 & 0.353 & 72.962 & 74.783 \\
PCHG & 0.495 & 0.490 & 3.111 & 6.774 & 6.796 & 11.564 & 0.569 & 0.602 & 95.744 & 97.845 \\
L2L & 0.966 & 0.927 & 48.826 & 47.284 & 46.866 & 47.918 & 0.097 & 0.097 & 2.298 & 2.279 \\
ListenFormer & \textbf{0.094} & \textbf{0.097} & \textbf{1.036} & \textbf{1.652} & \textbf{5.004} & \textbf{7.060} & \textbf{0.704} & \textbf{0.709} & \textbf{107.204} & \textbf{107.524} \\

DiffListener & 0.964 & 0.954 & 19.474 & 23.194 & 18.327 & 19.859 & 0.248 & 0.231 & 61.898 & 60.246 \\

\midrule
\rowcolor{gray!20}
\multicolumn{11}{c}{\textit{CCDb+}} \\

RLHG & 0.364 & 0.320 & 6.263 & 8.607 & 5.452 & 8.607 & 0.179 & 0.112 & 52.187 & 37.991 \\
PCHG & 0.289 & 0.184 & 2.330 & 1.853 & 4.941 & 1.854 & 0.318 & 0.200 & 69.901 & 51.594 \\
L2L & 0.554 & 0.441 & 17.121 & 15.525 & 16.854 & 15.525 & 0.101 & 0.098 & 24.965 & 20.771 \\
ListenFormer & \textbf{0.056} & \textbf{0.059} & \textbf{0.389} & \textbf{1.041} & \textbf{2.998} & \textbf{0.105} & \textbf{0.447} & \textbf{0.290} & \textbf{83.554} & \textbf{61.134} \\

DiffListener & 0.621 & 0.509 & 10.657 & 12.881 & 9.852 & 13.881 & 0.159 & 0.131 & 48.975 & 41.801 \\

\midrule
\rowcolor{gray!20}
\multicolumn{11}{c}{\textit{ViCo}} \\

RLHG & 0.353 & 0.473 & 4.913 & 9.583 & 35.834 & 48.281 & 0.577 & 0.516 & 95.362 & 88.994 \\
PCHG & 0.359 & 0.279 & 3.287 & 2.738 & 33.153 & 39.640 & 0.657 & \textbf{0.537} & 102.912 & 91.103 \\
L2L & 1.416 & 1.205 & 64.104 & 55.072 & 56.242 & 60.521 & 0.110 & 0.113 & 25.283 & 26.041 \\
ListenFormer & \textbf{0.085} & \textbf{0.082} & \textbf{1.033} & \textbf{1.588} & \textbf{31.733} & \textbf{39.499} & \textbf{0.789} & 0.532 & \textbf{113.328} & \textbf{92.082} \\

DiffListener & 1.267 & 1.157 & 31.110 & 33.167 & 44.111 & 52.246 & 0.328 & 0.292 & 69.851 & 63.442 \\

\midrule
\rowcolor{gray!20}
\multicolumn{11}{c}{\textit{ViCo-X}} \\

RLHG & 0.344 & 0.264 & 18.926 & 14.599 & 37.558 & \textbf{30.325} & 0.003 & 0.003 & 4.656 & 0.000 \\
PCHG & \textbf{0.306} & 0.432 & \textbf{14.793} & 22.318 & 37.443 & 116.919 & \textbf{0.302} & \textbf{0.160} & \textbf{57.649} & 0.000 \\
L2L & 0.557 & \textbf{0.244} & 30.819 & \textbf{13.690} & 54.300 & 49.953 & 0.043 & 0.044 & 0.048 & 0.000 \\
ListenFormer & 0.526 & 0.445 & 31.707 & 24.737 & \textbf{35.776} & 65.800 & 0.161 & 0.021 & 44.562 & 0.000 \\

DiffListener & 0.444 & 0.374 & 19.922 & 19.289 & 37.515 & 33.511 & 0.069 & 0.030 & 30.200 & 0.000 \\

\bottomrule

\end{tabular}
\end{table}

\setlength{\tabcolsep}{2.0pt}
\renewcommand{\arraystretch}{0.9}

Tables~\ref{tab:teaser_results}, \ref{tab:smirk_results} and \ref{tab:emoca_results} summarize the RECAL-Bench results using the TEASER, SMIRK and EMOCA representations. Overall, ListenFormer achieves the strongest performance across datasets and facial representations, consistently obtaining the lowest $L2$ and FD scores on most datasets, including RealTalk, NoXi, NoXi-J, MARS, UDIVA, CCDb+ and ViCo. These results indicate superior appropriateness and robustness across diverse 3DMM frameworks.

ListenFormer also produces the most dynamic listener behaviours, achieving the highest Variation and Diversity scores in most settings. In contrast, L2L exhibits limited behavioural variability, while DiffListener generates more diverse responses than L2L but remains less dynamic than ListenFormer. PCHG consistently yields higher variation and diversity than RLHG, suggesting that it captures richer listener dynamics despite its simpler recurrent formulation.

For speaker-listener synchrony, RLHG and PCHG often achieve the strongest P-FD performance. RLHG frequently attains the lowest P-FD scores under TEASER framework, while PCHG demonstrates competitive synchrony across SMIRK and EMOCA. This suggests that recurrent approaches remain effective at modeling temporal alignment with speaker behaviour. Nevertheless, ListenFormer remains competitive and achieves the best synchrony performance on several datasets, including UDIVA, CCDb+ and ViCo.

ViCo-X emerges as the most challenging dataset, with all methods showing lower appropriateness, synchrony and especially motion diversity. The acted nature of its dialogues, characterized by limited listener expressiveness and facial changes occurring primarily during speech, likely contributes to this difficulty and highlights the challenges of modeling listener behaviour under low-resource and culturally distinct settings.

Finally, despite leveraging pre-trained models and a diffusion-based formulation, DiffListener consistently underperforms simpler baselines across most metrics. This suggests that current diffusion-based approaches may not yet fully exploit the available conversational cues for listener modelling and that architectures originally designed for narrower settings, such as listener-specific, may struggle to generalize across diverse datasets.

To further validate the observed differences and assess the equivalence of the evaluated predictions, we perform TOST across 160 model comparisons. The resulting $p$-values are below $0.05$, supporting equivalence within the predefined bounds.


Overall, RECAL-Bench reveals trade-offs among existing approaches: ListenFormer offers strong appropriateness and diversity, while RLHG and PCHG show advantages in synchrony. Despite its strong performance, ListenFormer \textbf{(1)} requires listener reference input, \textbf{(2)} produces a single deterministic response, and \textbf{(3)} exhibits jittery rendered motion.

\subsection{Generalization Across Conversational Settings}
\label{sec:da}

\vspace{-1.5em} 
\setlength{\tabcolsep}{0.7pt}
\renewcommand{\arraystretch}{0.82}

\begin{table}[!ht]
\centering
\footnotesize
\caption{Cross-dataset evaluation on RECAL-Bench using the TEASER representation. Models are trained on one dataset and evaluated on another.}
\label{tab:cross_dataset_fv}

\begin{tabular}{lcccccccccc}
\toprule

\multirow{2}{*}{\textbf{Model}} &
\multicolumn{2}{c}{\textbf{L2}~$\downarrow$} &
\multicolumn{2}{c}{\textbf{FD}~$\downarrow$} &
\multicolumn{2}{c}{\textbf{P-FD}~$\downarrow$} &
\multicolumn{2}{c}{\textbf{Variation}~$\uparrow$} &
\multicolumn{2}{c}{\textbf{Diversity}~$\uparrow$} \\

\cmidrule(lr){2-3}
\cmidrule(lr){4-5}
\cmidrule(lr){6-7}
\cmidrule(lr){8-9}
\cmidrule(lr){10-11}

& Val & Test & Val & Test & Val & Test & Val & Test & Val & Test \\
\midrule

\rowcolor{gray!20}
\multicolumn{11}{c}{\textit{RealTalk $\rightarrow$ NoXi-J}} \\

RLHG & 1.403 & 1.451 & 29.193 & 32.674 & 34.721 & 36.862 & 0.702 & 0.842 & 105.616 & 109.651 \\
PCHG & 0.805 & 0.701 & 4.398 & 7.774 & 15.726 & 19.958 & 0.909 & 0.875 & 122.380 & 119.460 \\
L2L & 2.330 & 2.133 & 82.978 & 76.324 & 91.257 & 86.211 & 0.461 & 0.464 & 0.534 & 56.168 \\
ListenFormer & \textbf{0.030} & \textbf{0.027} & \textbf{0.187} & \textbf{0.224} & \textbf{10.868} & \textbf{13.849} & \textbf{1.091} & \textbf{1.034} & \textbf{134.479} & \textbf{128.890} \\

DiffListener & 2.989 & 2.838 & 75.220 & 73.009 & 74.367 & 77.702 & 1.249 & 1.229 & 138.423 & 136.623 \\

\midrule

\rowcolor{gray!20}
\multicolumn{11}{c}{\textit{NoXi-J $\rightarrow$ NoXi}} \\

RLHG & 1.453 & 1.782 & 43.198 & 55.937 & 43.421 & 62.829 & 0.566 & 0.634 & 96.135 & 101.539 \\
PCHG & 0.644 & 0.880 & 3.876 & 3.914 & 46.427 & 36.741 & 1.004 & 1.256 & 128.152 & 142.115 \\
L2L & 1.700 & 2.232 & 61.966 & 86.693 & 62.505 & 84.782 & 0.221 & 0.225 & 38.669 & 38.987 \\
ListenFormer & \textbf{0.032} & \textbf{0.042} & \textbf{0.325} & \textbf{0.471} & \textbf{43.397} & \textbf{33.179} & \textbf{1.185} & \textbf{1.439} & \textbf{139.104} & \textbf{152.391} \\

DiffListener & 1.856 & 2.363 & 57.442 & 76.285 & 54.218 & 77.630 & 0.281 & 0.302 & 66.753 & 69.102 \\

\midrule

\rowcolor{gray!20}
\multicolumn{11}{c}{\textit{CCDb+ $\rightarrow$ ViCo}} \\

RLHG & 3.136 & 2.779 & 137.731 & 134.992 & 115.370 & 114.759 & 0.587 & 0.397 & 97.304 & 77.597 \\
PCHG & 1.229 & 0.560 & 21.35 & 7.383 & 59.933 & 53.585 & \textbf{1.762} & \textbf{1.053} & \textbf{172.545} & \textbf{133.270} \\
L2L & 3.693 & 3.126 & 161.860 & 144.745 & 118.009 & 123.554 & 0.323 & 0.330 & 47.716 & 47.057 \\
ListenFormer & \textbf{0.113} & \textbf{0.123} & \textbf{3.610} & \textbf{4.472} & \textbf{43.040} & \textbf{41.963} & 1.715 & 0.937 & 169.920 & 126.622 \\

DiffListener & 4.008 & 3.613 & 161.512 & 158.627 & 123.113 & 130.201 & 0.433 & 0.456 & 83.719 & 85.848 \\

\midrule

\rowcolor{gray!20}
\multicolumn{11}{c}{\textit{NoXi $\rightarrow$ NoXi (Unseen Languages)}} \\

RLHG & - & 1.631 & - & 42.771 & - & 48.660 & - & 0.709 & - & 104.881 \\
PCHG & - & 0.805 & - & 2.685 & - & 39.168 & - & 0.986 & - & 127.291 \\
L2L & - & 1.564 & - & 50.855 & - & 62.156 & - & 0.248 & - & 41.476 \\
ListenFormer & - & \textbf{0.013} & - & \textbf{0.040} & - & \textbf{36.740} & - & \textbf{1.158} & - & \textbf{138.753} \\

DiffListener & - & 1.645 & - & 41.936 & - & 52.414 & - & 0.340 & - & 71.684 \\

\bottomrule

\end{tabular}
\end{table}

Table~\ref{tab:cross_dataset_fv} evaluates cross-dataset generalization across different conversational settings. The transfer scenarios introduce variations in recording conditions, interaction styles, participant demographics, and languages, providing an assessment of model robustness under distribution shifts.


Overall, ListenFormer shows the strongest generalization, achieving the lowest $L2$ and FD scores with competitive Variation and Diversity. It outperforms other methods across the \textit{RealTalk $\rightarrow$ NoXi-J}, \textit{NoXi-J $\rightarrow$ NoXi}, and \textit{CCDb+ $\rightarrow$ ViCo} scenarios and achieves the best performance across all metrics on \textit{NoXi $\rightarrow$ NoXi (Unseen Languages)}, indicating generalization beyond language-specific cues.

PCHG shows stronger cross-setting robustness than RLHG, achieving lower FD and higher Variation and Diversity in most scenarios. In contrast, RLHG generally exhibits larger drops in appropriateness and behavioural diversity, while L2L maintains limited variability and DiffListener generalizes less effectively across heterogeneous settings.

Overall, these results demonstrate that ListenFormer transfers more effectively across conversational domains and languages, while the complementary strengths of PCHG in expressiveness and RLHG in synchrony highlight the continued challenge of robust listener modelling under diverse conversational conditions.

\vspace{-0.2em}
\section{Conclusion}

In this work, we introduce \textbf{RECAL-Bench}, a unified benchmark for listener facial expression generation, harmonizing multiple dyadic conversational datasets. RECAL-Bench standardizes data processing, facial representations, and evaluation protocols, and benchmarks representative SOTA models under consistent settings.

Our extensive in-dataset and cross-dataset evaluations reveal that transformer-based approaches offer improved robustness to domain and language shifts, yet existing methods still struggle to generalize across diverse conversational settings. We further find that 3DMM representations and feature extraction pipelines significantly influence performance, underscoring the need for standardized evaluation.

A limitation of this work is its reliance on off-the-shelf state-of-the-art models as representative baselines. Their performance is constrained by the architectures, feature representations, and modelling assumptions of the original implementations, potentially limiting the benchmark's ability to capture the full potential of listener facial expression generation. Developing models tailored to the diverse settings of RECAL-Bench remains an important direction for future work.

We believe RECAL-Bench provides a unified framework for consistent evaluation across datasets, modalities and facial representations. Future work will leverage it to develop more robust and context-aware models capable of handling domain shifts, cross-lingual interactions, and demographic and cultural variations for real-world deployment.

\section*{Acknowledgements}
Abhinav Dhall's research is partially supported by the Australian Research Council under Grant DP260100218. The authors would also like to thank Indian Institute of Technology Ropar for providing the facilities and support.

\bibliographystyle{splncs04}
\bibliography{main}
\end{document}